# DataGEMS - Next Generation Intelligent Dataset Search

Sihem Amer Yahia[4,6], Beatriz Flamia Azevedo[2], Beatrice Amico[12], Bianca Benelli[12], Antonis Bezes[7], Sarab Boussouar[4,6], Zoé Chevallier[12], Carlo Combi[12], Jonathan Fürst[13], Thora Hagen[9], Paweł Kamocki[9], George Katsogiannis-Meimarakis[1,6], Vassiliki Kotroni[7], Georgia Koutrika[1], Eleni Petra[1], Gabriel A. Leite[2], Matteo Lissandrini[12], Silviu Maniu[4,6], Niccolò Marastoni[12], Krzysztof Natalicz[8], Farhad Nooralahzadeh[13], Themis Palpanas[11], Giorgos Papanikos[3], Lucas Peirone[4, 6], Ana I. Pereira[2], Elisa Quintarelli[12], Yanlin Qi[11], Fabio Scherrer[13], Friedemann Schwenkreis[5], Sophia Sideri[11], Tania Silva[2], Mike Xydas[1], Kurt Stockinger[13]

[1]Athena Research Center, Greece
[2]CeDRI, Bragança Polytechnic University, Portugal
[3]CITE, Greece
[4]CNRS, French National Centre for Scientific Research, France
[5]DHBW, Baden-Wuerttemberg Cooperative State University, Germany
[6]University of Grenoble Alpes, France
[7]NOA, National Observatory of Athens, Greece
[8]Idego, Poland
[9]IDS, Leibniz-Institut für Deutsche Sprache, Germany
[10]Scayle, Leon, Spain
[11]Universite Paris Cite, France
[12]University of Verona, Italy
[13]Zurich University of Applied Sciences, Switzerland

***Abstract*—Data is an asset that spurs innovation, drives decision making, improves operations and impacts science, environment, health, energy, education, industry, and society in general. Nevertheless, the expanding sea of data remains mostly unexplored and underutilized. The EU-funded DataGEMS project aims to change that by offering a next-generation dataset discovery and management ecosystem that will provide algorithms to make datasets discoverable, combinable and explorable.**

**We introduce the main architecture of DataGEMS with the goal to develop state-of-the-art data management, natural language processing and machine learning technology to discover and analyze datasets of different data modalities such as tabular data, text documents, knowledge graphs, and images. We explain how we implemented the DataGEMS platform to handle challenging use cases from mathematics, language processing, and meteorology.**

## I. Introduction

Data has become essential to scientific discovery, evidence-based policymaking, education, industry, and innovation. Yet the growing volume and diversity of available data does not automatically translate into better knowledge or decisions. Relevant datasets are distributed across repositories and infrastructures, described using heterogeneous metadata, and represented in formats ranging from tables and documents to knowledge graphs, images, and continuously generated data streams. As a result, identifying the right data remains a difficult and time-consuming task, particularly when users cannot precisely formulate their needs, do not know the structure of the available collections, or must combine information from multiple datasets.

Conventional dataset search services address only part of this problem. They typically rely on manually provided metadata and keyword-oriented retrieval, requiring users to understand the terminology, schemas, and organization of the collections they search (Brickley2019). Such mechanisms are often insufficient for complex information needs that depend on the actual contents of datasets, relationships across datasets, or an evolving understanding of the user’s goal. Dataset discovery must therefore move beyond locating records that contain matching terms. It must help users understand what data exist, determine whether this data is suitable for a task, inspect relevant information within it, and identify how multiple datasets can be combined.

DataGEMS (https://datagems.eu/), short for Data Discovery Platform with Generalized Exploratory, Management, and Search Capabilities, addresses this challenge through a next-generation dataset discovery and management ecosystem. The project aims to make datasets discoverable, combinable, and explorable by bringing together data management, natural language processing, and machine learning. It is designed to support heterogeneous data modalities, including tabular data, text documents, knowledge graphs, and images, while promoting the principles of data FAIRness, openness, and reuse.

Finding and reusing digital datasets presents several major challenges, beginning with *fragmented and heterogeneous data*, where data is distributed across repositories, described by incomplete or inconsistent metadata, and formatted in diverse forms such as tables, text documents, images, knowledge graphs, and data streams. This is compounded by *limitations of keyword and metadata matching*, a conventional approach that falsely assumes users know provider terminology and that dataset descriptions accurately reflect content, often causing relevant data to be missed or retrieved datasets to prove unsuitable upon inspection. Search must therefore be treated as an iterative operation.

Additionally, discovery involves an *exploratory and evolving process*, where users begin with broad or ambiguous objectives without knowing which datasets exist, requiring an iterative journey of refining queries as their needs and understanding of available data develop (Idreos et al. 2015). Even after retrieving datasets, users encounter *post-retrieval evaluation and integration challenges*, needing to inspect dataset contents, determine task suitability, locate specific internal information, and figure out how to combine complementary sources to satisfy complex needs.

Finally, transitioning to natural language interfaces introduces the challenge of *natural language intent interpretation*, which requires search systems to accurately interpret user intent, map requests to dataset concepts, and effectively guide users through incomplete or ambiguous questions while maintaining user control and trust.

To realize this vision, DataGEMS combines four complementary capabilities.

First, **intelligent data profiling** enriches structured and unstructured datasets with representations describing their structure, content, and semantics relevant to discovery. Such profiles can include structural information and statistics, as well as automatically extracted keywords and textual summaries. They provide users more details of available datasets and establish a richer basis for subsequent search and exploration.

Second, **natural language dataset discovery** allows users to express information needs in familiar language rather than through repository-specific keywords, formal query languages, or detailed knowledge of dataset schemas. DataGEMS considers both dataset metadata and content when identifying datasets relevant to a question. Its discovery capabilities extend beyond finding a single dataset to exploring information within datasets and identifying combinations of datasets that collectively satisfy a user request.

Third, **cross-dataset modeling and combination** provide a foundation for connecting heterogeneous resources. The DataGEMS ecosystem includes the MoMa model (Model for Management of Analytics) - a unified data model built on the paradigm that user tasks, machine learning models, datasets, and analytical pipelines themselves are represented and managed as interlinked data nodes within a single property graph. Architecturally, MoMa is structured into three layers: a *Functional Layer* with integrated modules for Task Management, Analytical Pattern Management, and Data Management; a *Logical Layer* defining a formal property graph schema for queryable entities and relationships; and a *Physical Layer* utilizing graph stores, vector indexes, and multimodal repositories. Central to MoMa are Analytical Patterns, which structure workflows as directed graphs of data processing operators that receive inputs and yield outputs, enabling execution traces and multi-dimensional evaluations across system runtime, data quality, human engagement, and ecological impact to support provenance tracking and performance-aware reusability.

Declarative AI engines like LOTUS (Patel et al., 2025), PALIMZEST (Liu et al., 2024), Stretto (Sanmartino et al. 2026), DocETL (Shankar et al., 2024), ELEET (Urban and Binnig, 2024), and BARGAIN (Zeighami et al. 2025) focus on providing domain-specific declarative operators, learned query execution, or runtime query optimization for executing AI workloads over heterogeneous text and tabular data. In contrast, the MoMa model addresses a broader challenge by unifying the representation of all underlying data artifacts—modeling datasets, user tasks, machine learning models, and execution pipelines (Analytical Patterns) as queryable, interlinked nodes within a single graph framework. Consequently, while declarative engines optimize and execute localized query operations, MoMa provides an overarching cross-dataset modeling, provenance tracking, and performance-aware reusability layer within which these declarative engines and operators function as modular components inside end-to-end analytical patterns.

Fourth, **transparent AI-assisted exploration** turns discovery into a guided process. Recommendations help users reformulate or extend their queries, explore related datasets, and refine an incomplete information need. The project also seeks to improve alignment with user intent and increase transparency by explaining the responses.

These capabilities establish a shift from conventional dataset retrieval **to intelligent dataset search** whereas a system does not only rank datasets against a query but also designs machine-interpretable descriptions of the available data, interprets natural language requests, reasons over dataset contents and relationships, supports exploration within and across datasets, recommends next steps, and **helps users assess the usefulness of discovered resources**.

DataGEMS develops this vision through several data-intensive use cases, representing different types of users, data, and discovery needs. They include supporting stakeholders affected by weather and climate conditions, facilitating access to language data and tools, and assisting higher-education students studying mathematics. Their diversity provides a practical basis for investigating whether intelligent dataset-search methods can operate across disciplinary boundaries rather than being restricted to a single repository or domain.

This paper presents the motivation, principles, and technical foundations of the DataGEMS approach to next-generation intelligent dataset search. It explains why dataset discovery should be understood as an exploratory, content-aware, and user-guided process; describes the main capabilities through which the DataGEMS ecosystem supports this process. Ultimately, DataGEMS seeks to narrow the gap between the availability of data and the ability of users to find, understand, combine, and reuse it effectively.

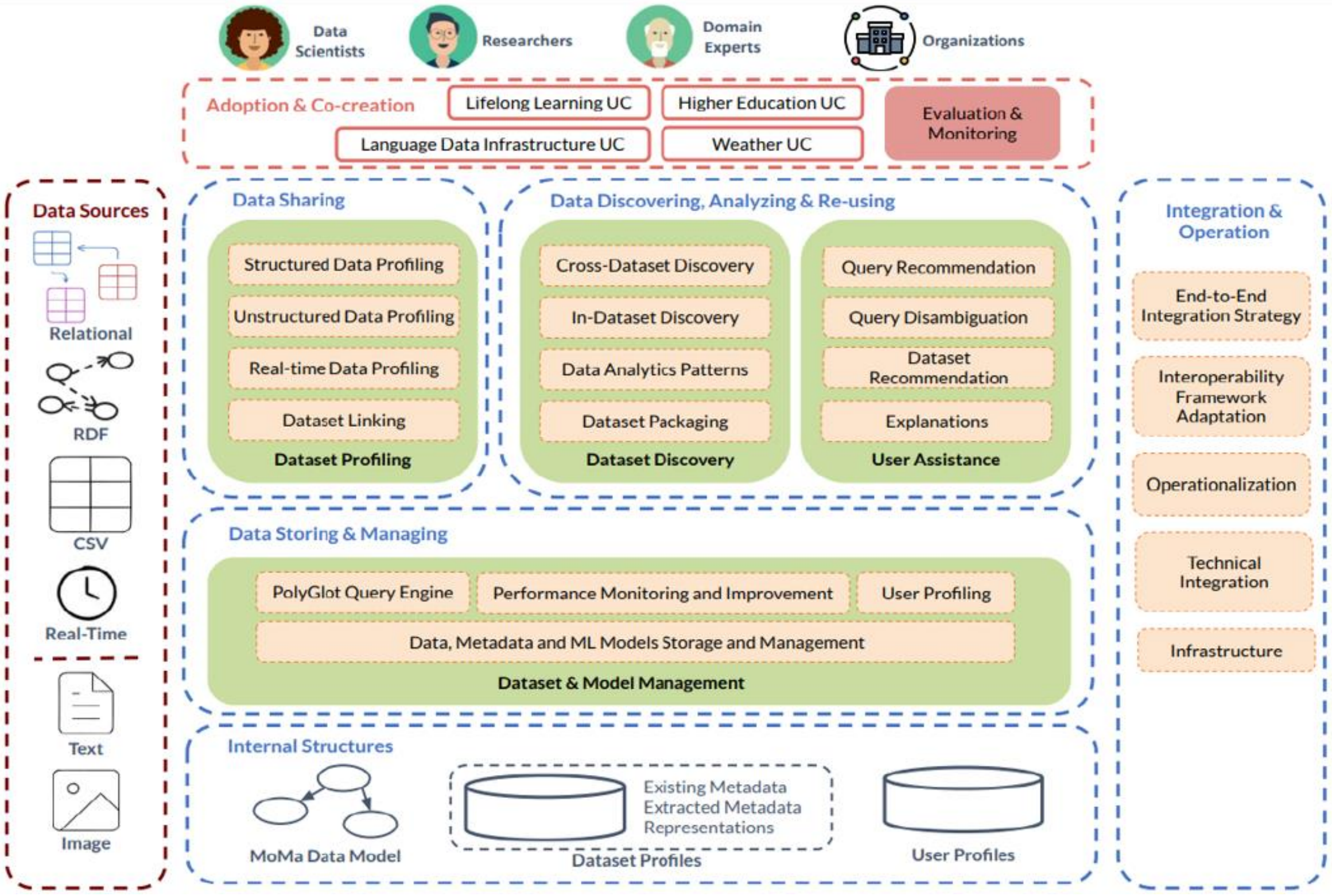

*Figure 1: DataGEMS Architecture.*

## II. The DataGEMS Vision

DataGEMS envisions dataset discovery as an intelligent, interactive, and user-centered process that supports users to realize their information needs with effective data. Rather than treating search as a one-time retrieval task, DataGEMS aims to help users find, understand, explore, and combine heterogeneous datasets through a unified discovery and management ecosystem.

DataGEMS enables a future in which users of any technical background can simply express their needs in natural language and find the data they are looking for. By considering both metadata and dataset content, the ecosystem will identify relevant datasets, locate information within them, and discover combinations of datasets that collectively satisfy a request. A graph-based data model supports connections across heterogeneous sources, while AI-assisted recommendations guide users in refining queries and exploring related data.

Together, these capabilities transform dataset search into a guided discovery journey. The goal is to help users understand why datasets are relevant, assess their suitability, identify useful relationships, and determine how to combine and reuse them. This bridges the gap between data providers and data consumers, making complex data resources more discoverable, accessible, and reusable.

DataGEMS is a natural extension of the previous EU project INODE – Intelligent Open Data Exploration (Amer-Yahia et al. 2022) that laid the scientific and engineering foundations for exploring heterogeneous open data sets with a focus on astrophysics, policymaking, and cancer research. While INODE made significant progress in data management and machine learning research before the LLM era took off in late 2022, DataGEMS pushes technological limits by leveraging state-of-the-art agentic AI to tackle a broader set of use cases.

## *III.* The DataGEMS Architecture

Figure 1 provides a layered view of the DataGEMS platform architecture. The platform takes in heterogeneous data sources: relational databases, CSV files, RDF knowledge graphs, text and PDF documents, images, and real-time streams. Four groups of services process these sources. Dataset Profiling turns raw datasets into discoverable assets. Structured, unstructured and real-time profilers produce dataset profiles that extend the MLCommons Croissant format (Akhtar et al. 2024), and a dataset linker connects related datasets.

*Data Discovering, Analyzing, and Re-using* consists of two parts. Dataset Discovery covers cross-dataset and in-dataset discovery, analytical patterns, and dataset packaging. User Assistance covers query disambiguation, query and dataset recommendation, and explanations.

*Data Storing & Managing* relies on a polyglot query engine that runs operations over different data models. It also provides user profiling, performance monitoring, and storage of data, metadata, and ML models.

Finally, the *Internal Structures* hold the state that all services share: the MoMa data model, the dataset profiles (existing metadata, extracted metadata and learned representations), and the user profiles.

The vertical *Integration & Operation* column in Figure 1 covers what all services share: the integration strategy, the infrastructure, and the operational services. At the top, *Adoption & Co-creation* places the four use cases (math education, language and weather) on the same platform, with a common evaluation and monitoring layer. All services are independent microservices with REST/OpenAPI interfaces and are reached through the DataGEMS Gateway.

## IV. Design of the Major Data Services

The main services of the DataGEMS architecture are shown in Figure 2.

### *A. Data Set Profiling*

A central component of the platform is the **data profiler** for generating comprehensive metadata describing datasets in terms of their semantics, structure, provenance, and potential linkability. The metadata is essential for supporting dataset discovery, interoperability, and reuse across heterogeneous data ecosystems. In addition, the profiling process captures licensing information and legal status, thereby facilitating compliant data access and usage.

The DataGEMS platform unifies the management of datasets spanning multiple data models and modalities. Supported data types include structured data, such as tabular datasets and relational databases; unstructured data, including text documents and PDF files; multimedia content, such as images; semantic data

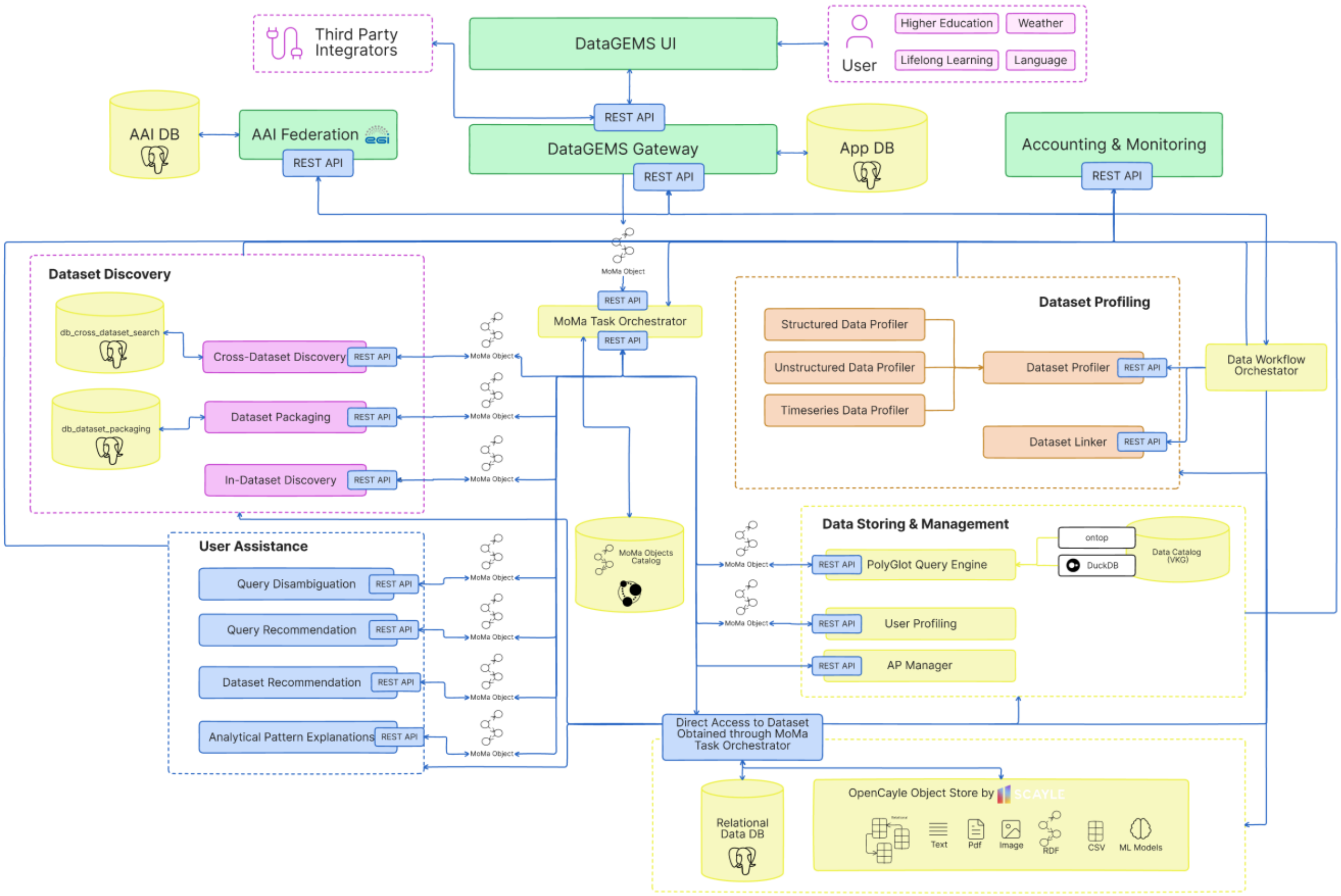

*Figure 2: DataGEMS services.*

represented as RDF knowledge graphs; and real-time streaming data sources.

DataGEMS adopts and extends the **MLCommons Croissant** metadata specification,[1] which is itself based on the **Schema.org Dataset** vocabulary.[2] Croissant provides a standardized and machine-readable metadata framework designed to facilitate machine learning workflows. A Croissant profile describes all data distributions associated with a dataset, including their formats, locations, access mechanisms, and structural characteristics. This information enables automated dataset ingestion by a wide range of analytical and machine learning tools, thereby reducing the effort required for dataset integration and preparation.

Furthermore, because Croissant builds upon the widely adopted Schema.org Dataset schema, it enables the discoverability of datasets beyond the boundaries of the repositories in which they are hosted. Datasets described using Croissant can be indexed by external discovery services, including **Google Dataset Search**, increasing their visibility and accessibility within the broader data ecosystem. Within DataGEMS, the Croissant format is further extended to support more data formats and more descriptive data profiles.

The major components of dataset profiling are:

The **structured dataset profiler** analyzes tabular and relational data sources, including CSV, Excel, relational databases, and JSON files. It extracts schema information, descriptive statistics, automatically generated data quality indicators, and semantic annotations, thereby supporting dataset discovery, search, and interoperability.

The **unstructured dataset profiler** targets textual resources such as documents and PDFs. By combining optical character recognition (OCR) and LLMs, it derives keywords, summaries, and semantic metadata

---

[1] ML Commons Croissant: https://github.com/mlcommons/croissant

[2] Dataset - Schema.org: https://schema.org/Dataset

that improve discoverability and facilitate cross-dataset linking.

For dynamic data sources, the **real-time dataset profiler** continuously processes streaming and time-series data for specific use cases. Using landmark and sliding-window techniques, it generates aggregated statistics, temporal summaries, and anomaly detection results while maintaining up-to-date metadata for evolving datasets.

Complementing the profiling functions, the **dataset linking** component identifies semantic and structural relationships across possibly heterogeneous datasets, mainly based on metadata similarity, shared attributes, and extracted concepts. This component performs both basic linking between pairs of dataset profiles and composite linking among multiple dataset profiles, allowing the specification of different weights for different similarity criteria. The discovered relationships support dataset integration, cross-domain analysis, and navigation within the broader data ecosystem.

The **legal and ethical metadata management** component captures information related to licensing, intellectual property rights, data protection requirements, and ethical considerations. A dedicated metadata scheme is being developed to capture the multitude of legal and ethical issues that can affect the datasets (Kamocki, 2025). By recording ownership, sharing and re-use conditions, data protection practices, and transparency information, this component supports adherence to regulatory frameworks such as the copyright directives, GDPR and the EU AI Act (Act 2024), enabling trustworthy, lawful and responsible data sharing and reuse of datasets.

## *B. Data Discovery*

To enable users to discover and harness datasets that are stored in the DataGEMS platform, the **data discovery services** offer diverse paths for expressing complex data needs. These services aim to empower the search and exploration of datasets and their contents through natural language, the analysis of data usage patterns to create new ways to use the available data, and the creation of dataset packages to better satisfy user queries that are not covered by a single dataset.

DataGEMS also considers the combination of datasets into packages, so when a NL question requests a dataset, it is possible to also suggest packages of datasets that might be more useful. At the same time, all the executed workflows and queries are stored and analyzed in the form of APs, allowing the platform to uncover more possibilities and uses of the available data. Data discovery has four components.

The **In-Dataset Discovery** component provides powerful operators that allow users to explore a single dataset and obtain answers to their natural language questions. Given that datasets can contain different data modalities (e.g., text files, tabular files, relational databases, etc.) this component must implement different ways to answer the user questions without exposing this technical burden to the user. To achieve this, multiple subtasks are implemented based on LLMs. For instance, if the dataset consists of a relational database (RDB), the question must be translated into SQL (also known as Text-to-SQL). Similarly, if the dataset contains text files, the component works directly over the relevant text snippets to synthesize the answer to the user’s question. For each subtask, the component leverages multiple LLM techniques such as in-context learning and chain-of-thoughts to provide consistent answers and satisfy such a wide range of operations.

The **Cross-Dataset Discovery** component is responsible for searching and retrieving datasets that are relevant to the question submitted by the user.
While In-Dataset Discovery can answer questions over a specified dataset, the user might not always know which dataset fits their needs. This is where the two components synergize.

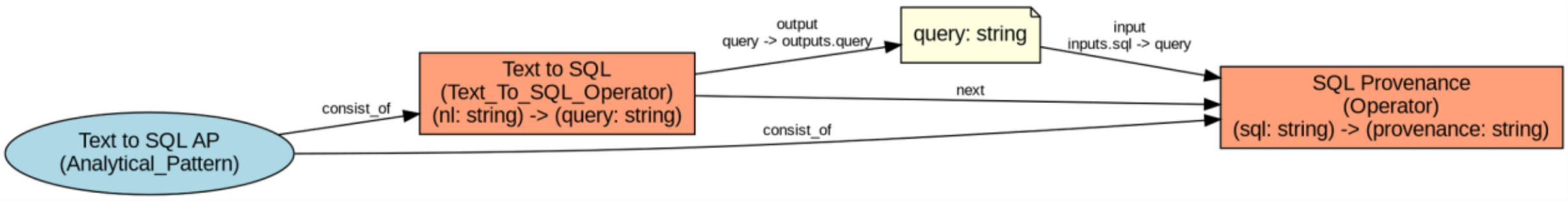

*Figure 3: Example of an analytical pattern for Text-to-SQL translation.*

To facilitate and accelerate the discovery of needed datasets, this component creates and maintains a dedicated index. The index holds the meta-data and contents of the datasets, after they have been pre-processed and filtered so that only contents that are useful for retrieval are kept (e.g., discarding repetitive numerical data). The data stored in the index is represented by both sparse and dense embedding vectors that enable fast nearest neighbor search against the embedding of the user question. The component uses one of the two embedding types, namely dense and sparse, or a combination of both, based on the question. For example, if a user asks for “Nicknames given to Dresden throughout history”, the system might take advantage of sparse embeddings that are better at retrieving exact mentions of words in the question to retrieve texts that mention Dresden. Additionally, the component can perform filtering of the retrieved texts to reduce false positives and improve retrieval performance.

The **Dataset Packaging** component combines datasets available in the platform to create packages that reveal additional value to the users compared to when used individually. For example, when Cross-Dataset Discovery retrieves a dataset for a question posed by a user, Dataset Packaging can also suggest packages that contain this dataset and might provide more insights into data than a single dataset.

The component optimizes three main objectives, based on dataset metadata and inter-dataset links: (a) coverage of key aspects/topics in the input set, (b) compatibility among datasets (e.g., joins/unions), and (c) redundancy reduction to avoid overlapping information in the created packages. The service leverages efficient search algorithms (such as reinforcement learning) to create packages that optimize this triple-objective formulation, ultimately delivering more useful packages.

The **AP Management** component leverages the MoMa graph model to turn the capabilities of the platform into reusable and executable workflows. Each workflow is expressed as an AP, a graph composed of operators connected by the data flow between them, and each operator represents one of the platform’s functionalities. APs are stored alongside the MoMa objects they relate to and with their execution metrics, so that a useful AP can be more easily reused. In addition, a set of AP primitives are designed to search for or generate an AP for a given task, store them, evaluate and compare them along four dimensions: system, data, ecology, and human. These primitives represent a preliminary step toward formalizing a full-fledged AP Management Algebra. They are intended to be extended in the future to incorporate additional functionalities and to support more complex AP management operations.

Each user request is a *Task*, for example “find weather datasets about Athens” (see Figure 3). The platform answers it with an AP, a directed acyclic graph of MoMa operators. Each operator is implemented by one of the services above. Operators take MoMa objects as input and return MoMa objects, so services can be combined freely, and every AP that runs is recorded in MoMa. This record makes results reproducible and it lets earlier APs be reused and recommended.

The *MoMa Task Orchestrator* handles interactive requests such as dataset search and question answering over data. It calls the operators of an AP in order and gives each one the dataset locations and permissions of the requesting user. The *Data Workflow Orchestrator* is built on Apache Airflow and runs long offline pipelines such as onboarding, profiling and periodic dataset linking, with a focus on monitoring and recovery from failures.

## *C. User Assistance Services*

The **user assistance services layer** realizes the transparent, AI-assisted exploration. When users perform *dataset search,* it recommends datasets related to the ones being. During *task execution* when users ask NL questions over the discovered datasets, it clarifies ambiguous requests before they are executed, suggests follow-up queries, and explains how each answer was derived from the underlying data.

All user assistance components are independent REST services that implement generic operators of the **MoMa** model and can be specialized for each use case. They retrieve user tasks, user profiles, dataset profiles, and APs from **MoMa**, and return suggested queries, dataset links, and explanations as **MoMa** objects that are forwarded to the user interface. Three of the four components rely on the LLM services of the platform, to propose clarifications, suggestions, or summaries that the user can inspect and accept or discard.

The major components of user assistance are the following.

The **Query Disambiguation** component interprets user intent before an NL question is executed. Using the profile of the target dataset, an LLM-based pipeline, optionally combined with rule-based lexicons and a gazetteer, detects spatial, temporal, entity, and scope ambiguities, for example whether “Zurich” refers to the city or the canton, or which period “last month” denotes. For each ambiguity, it explains its reasoning and proposes rephrased options and clarified queries. This system is designed to leave the final choice to the. It acts as the first operator of an AP and is used for natural language questions in the weather and language use cases.

The **Query Recommendation** component suggests follow-up NL queries that refine, narrow, or extend the current request. It combines the current query and its results with the user's profile and query history, maintained by the platform's user profiling service, and uses an LLM to generate personalized suggestions in NL. Personalization relies on a summarized version of the user’s profile which is built by the user profiling services from the user's history of interactions with our platform. For new users without a history, suggestions will be derived from the current query, dataset, and results alone. The query recommender is used in the mathematics use case, where users can look up materials and questions on specific mathematical topics. There, the component helps suggest follow-up natural language queries on related topics or material suited to the user’s level.

The **Dataset Recommendation** component suggests resources related to the dataset a user is currently exploring. Dataset metadata and content are encoded with a multilingual embedding model and complemented by the links produced by dataset linking. Candidates are then retrieved by similarity search and re-ranked according to the user's exploration history. Recommendations are precomputed offline for fast retrieval. The pipeline is reused across use cases with a domain-specific notion of item, such as educational materials, skills, or linguistic resources.

The **AP Explanations** component helps users understand where an answer comes from and how it was computed. Explanations are computed on request alongside the AP and stored in MoMa for reuse. For APs that execute SQL over relational or tabular data, it relies on the open-source PostgreSQL extension ProvSQL (Sen et al. 2026), which returns, for each result, the source tuples that contributed to it and an algebraic expression of how they were combined. For readability, the expressions are optionally summarized in NL by an LLM. For instance, for a query returning the topics of advanced mathematics questions that students answered wrongly, it lists the individual answers behind each topic. At the level of a whole AP, it reports which datasets were used at each step. Explanations are only offered when the user may access all underlying data.

## *D. Data Storage and Management*

The Data Storage and Management (DMM) layer provides the operational data processing backbone of the DataGEMS platform. Its role is to manage the execution of workflows spanning datasets, metadata, machine learning models, user information, and analytical processing jobs, while supporting the heterogeneous nature of the resources integrated within DataGEMS. Following established data management principles, the platform separates logical representations from physical storage, enabling services to operate over common abstractions independently of where data is stored and how it is represented. This approach facilitates interoperability across heterogeneous data models, promotes reusability of analytical workflows, and supports reproducibility and explainability throughout the platform.

A central design principle of DataGEMS is the coexistence of complementary representations for managing and accessing information: the MoMa model and a Virtual Knowledge Graph (VKG) system. On one hand, the MoMa model provides a unified object-centric view of datasets through their profiles, as well as users, machine learning models, and tasks through APs. On the other hand, the DMM models access the content of the various datasets through the Virtual Data Catalog, implemented via the Virtual Knowledge Graph (VKG) paradigm.

In particular, a VKG provides a semantic integration layer that enables unified access to distributed and heterogeneous data sources without requiring their integration at the physical level. Thus, the Data Storage and Management layer exploits the synergies between these representations by coordinating their access, management, and synchronization, enabling platform services to benefit simultaneously from the operational abstractions of MoMa and the semantic interoperability capabilities of VKGs. Through this, and also by coordinating and delegating operations to the other services, the DMM layer provides common entry-points for storing data and metadata, managing users and models, monitoring system performance, and executing exploratory and analytical operations across the different data repositories and processing services.

The main components of the Data Storage and Management layer are:

**The MoMa Object Catalog** provides the persistent repository for the core entities managed by the platform. Datasets, dataset profiles, machine learning models, tasks, APs, and users are represented as interconnected MoMa objects and stored together with their relationships and provenance information. User requests are realized through APs, directed acyclic graphs whose nodes correspond to data objects, and operations including data management, search, exploratory, and analytical operators.

APs are executable templates: each one is stored both as a prototypical workflow and as the execution traces of its runs. The two forms are complementary. The prototypical workflow, stored in the MoMa catalog, ensures reuse and explainability across the DataGEMS platform. The execution traces, stored in an AP execution log store, enable provenance tracking and reproducibility.

Thanks to the common language of APs, the DMM also serves as the common integration point through which platform services exchange information, while remaining independent from the physical storage technologies used by individual datasets. Within the MoMa Object Catalog, the DMM allows to track the metadata of datasets and their profiles. Hence, it manages the storage and retrieval of dataset descriptions, profiling results, and derived metadata produced by the Data Profiling services. It maintains both the original metadata provided by data owners and the metadata generated automatically by profiling, linking, and recommendation services. Access to all these objects is governed by the platform’s identity and permission service.

**The Virtual Data Catalog** provides a semantic integration layer based on the VKG paradigm. Rather than replicating data into a central repository, it exposes distributed and heterogeneous data sources through a unified semantic view, enabling their querying using common conceptual abstractions. Heterogeneous data sources available in the DataGEMS platform can be queried together using the SPARQL language. To integrate the data and query it, the Virtual Data Catalog first generates the input data, i.e., the ontology and mappings, using the metadata and profiles of the sources.

**The User and Model Management Services** maintain user profiles, preferences, interaction histories, and machine learning models used throughout the platform. User information supports personalized recommendation, query suggestion, and adaptive workflows, while the model repository stores trained models together with descriptive metadata, versioning information, and execution parameters. By treating models as first-class managed assets, the platform supports their discovery, reuse, and integration within APs as it is done with datasets and other resources.

**The Polyglot Query Engine** enables analytical operations across heterogeneous data models, including relational, tabular, document-oriented, graph, and semantic data sources. Rather than requiring users or services to interact with individual storage technologies, the engine provides a unified execution environment in which APs adopting specific query operators can access and combine information coming from multiple representations. The engine leverages both physical data repositories and the VKG system to answer complex requests, supporting data integration while preserving the autonomy of the original data sources.

### *E. Auxiliary Services*

Beyond the core data services, DataGEMS relies on a set of auxiliary services that provide the integration, security and operational backbone shared by all platform components and use cases. All services are packaged as containers and deployed on a Kubernetes cluster. The cluster is complemented by S3-compatible object storage, shared NFS storage, centrally managed relational and document storage instances, and GPU resources.

The Gateway API is the single-entry point for the DataGEMS web interface and for third-party clients. It authenticates users, enforces access control, routes requests to the backend microservices and stores user-related operational data. Authentication and authorization are handled by the DataGEMS AAI, based on OpenID Connect. The AAI federates trusted identity providers and manages fine-grained permissions on datasets. Through token exchange, it also keeps the identity of the requesting user as a request passes from one service to the next. As a result, open and restricted datasets contributed by the use-case partners can coexist on the same platform. In addition, a platform-wide LLM service gives all components shared access to large language models.

Finally, horizontal operational services cover the whole platform: Centralized log aggregation traces user activity across services; An accounting service records platform usage for KPI tracking; Monitoring services track and alert on health and resources as well as feed a public status page; Secure vault service manages service secrets.

DataGEMS also defines how components are built, released, and operated. Source control management system is defined per component. Automated pipelines build and publish container images, run static code analysis, vulnerability scans and tests, and generate documentation. Service requests and incidents are handled through a FitSM-based service management system and help desk.

For the use cases, this shared foundation means that a new domain or use case does not need new infrastructure. It is served by onboarding its datasets and enables adding use-case-specific interfaces on top of already deployed, secured, and monitored services. As the platform relies on open standards (REST and OpenAPI, OIDC/OAuth2, S3, containers), it stays portable and supports alignment with the European Open Science Cloud (EOSC).

### *F. DataGEMS Web Interface*

The DataGEMS web interface (app.datagems.eu), developed by Idego, is the main entry point for end users. It signs users in through the DataGEMS AAI and talks to the platform only through the Gateway API, so the access rules it shows are those the Gateway enforces. A user can start from a single natural-language question: the interface asks the Gateway to classify its intent and opens either dataset search or a conversation over data. Search results lead to dataset pages showing the profile produced by the profilers (metadata, files, statistics and quality indicators) together with recommended related datasets. Conversations run in-dataset discovery over the datasets the user selected, suggest follow-up questions and render answers as tables or maps; an expert mode shows the generated SQL. Users can also onboard their own datasets and follow their processing. Each use case has its own workspace (weather, mathematics, language); the language workspace hosts the feature-based corpus view (see Figure 6).

## V. Implementation of Challenging Use Cases

### *A. Mathematics*

MathE[3] is an educational platform designed to support the teaching and learning of mathematics at the higher education level. This digital platform brings together multiple-choice tests, explanatory documents, video content, and personalized learning mechanisms, enabling students to consolidate concepts and improve their mathematical skills independently (Azevedo, 2022).

The MathE ecosystem in DataGEMS addresses the automated recommendation of educational content including questions, video lessons, and supplementary materials, while providing personalized guidance to students to foster continuous learning and autonomous problem-solving. With DataGEMS resources support, it is expected to optimize the teaching-learning trajectory through adaptive algorithms that identify knowledge gaps and tailor the pedagogical load to each student's individual needs. To validate the impact of this approach and measure the effectiveness of the support mechanisms across different contexts and learner profiles, the proposal is methodologically structured around five pilot studies:

**Student Guidance:** This pilot uses students’ activity, profiles, and performance to suggest relevant natural language searches for learning activities in MathE, tailored to their interests and needs.

**Multiple Choice Question (MCQ) Recommendation:** Adaptively recommends mathematics questions according to students' responses, performance, and current levels of understanding.

**Educational Material Recommendation:** Identifies relevant learning materials, including documents and videos, based on students' current topics, activities, and learning contexts.

[3] mathe.ipb.pt

**Teacher Dashboard:** Provides analytical views of student performance across mathematical topics, difficulty levels, and other educational dimensions to support pedagogical decisions.

**Administrator Validation:** Supports the expert validation of automatically generated MCQs, including their correctness, difficulty, pedagogical relevance, and associated metadata and keywords. The current evaluation relies on expert reviews of generated content.

To illustrate that, we focus on the MCQ Recommendation pilot, which provides an adaptive learning environment where students receive personalized sequences of questions based on their performance and previous interactions.

The pilot has been developed through two recommendation approaches: a reinforcement learning-based recommender, in which an LLM orchestrates the selection among different recommendation strategies, and a Hill-Climbing-based recommender that optimizes question selection using students' performance and learning history, as illustrated in Figure 4. Both approaches aim to adapt to the learning experience by identifying suitable questions, balancing difficulty, and considering students' previous successes and difficulties.

In the implemented adaptive learning workflow, students are presented with successive sets of mathematics questions. Their answers are used to update information about their current level of understanding, learning progress, and areas of difficulty. Based on this updated information, the system selects subsequent questions to provide a personalized learning sequence. The application includes an interactive interface for answering questions, receiving feedback, and progressing through the recommended activities.

The pilot has also undergone two rounds of evaluation with students. The first evaluation was conducted on February 27, 2026, through the online MathGEMS Datathon, which brought together 59 international students, primarily from engineering programs, including participants from the Bragança Polytechnic University (UPB), Portugal. Participants interacted with the DataGEMS adaptive recommendation system and were invited to complete a post-study survey assessing their subjective learning experience, including perceived effort, mental demand, temporal demand, accomplishment, controllability, frustration, and satisfaction. The collected feedback provided insights into usability, workload, and potential improvements to the recommendation process. The second evaluation took place on June 5, 2026, in person at UPB, involving 30 Pre-Calculus students using the MathE-DataGEMS platform. This session evaluated generated and expert-validated mathematics questions using the existing MathE recommender, establishing a baseline for subsequent evaluations of DataGEMS recommendation approaches. The two pilots provided complementary insights into students' interactions with recommendation systems and informed further refinements, particularly regarding the number of recommended questions, question repetition, and the overall learning experience.

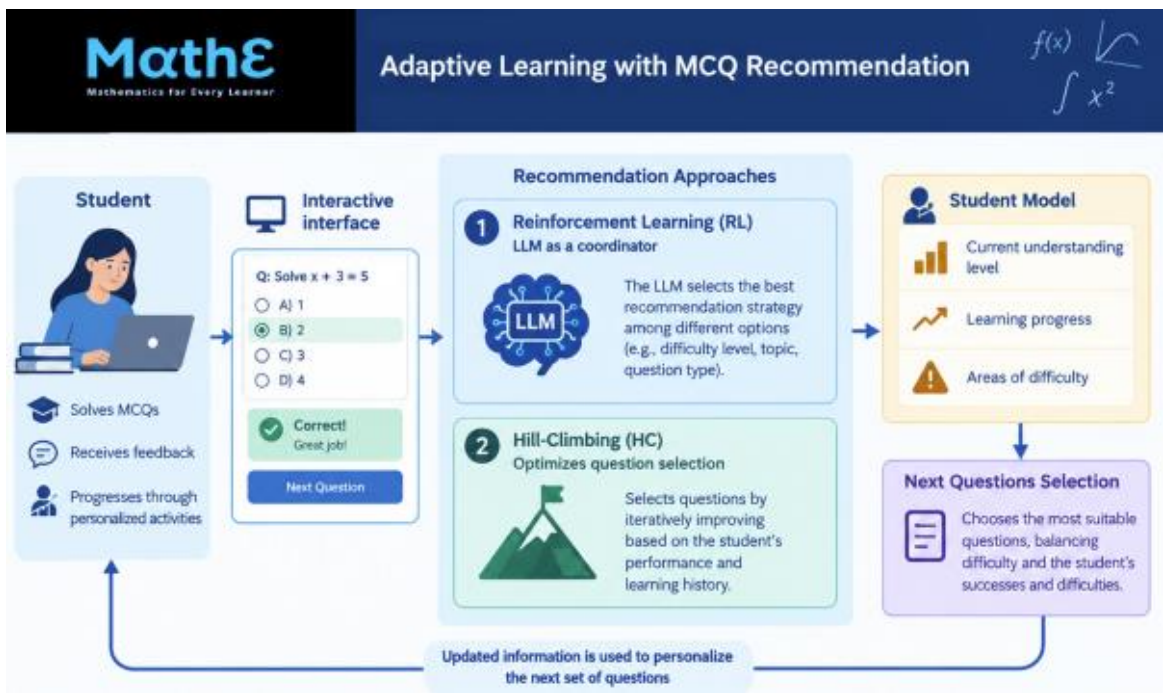

*Figure 5: Mathematics use case showing multiple choice questions for students along with recommended teaching material.*

### *B. Language*

Language data is among the most heterogeneous resources a discovery platform can encounter. Corpora range from richly annotated XML to plain text, and they vary along at least three dimensions: They span different languages, different centuries (along with linguistic variation), and potentially every topical domain and genre, from legal texts and scientific articles to literary fiction. Each collection also has its own requirements for metadata and preprocessing. As a result, finding and preparing suitable text typically takes up the largest share of a language research project, before any analysis begins. Established language infrastructures solve important parts of this problem: they store corpora, make them searchable through metadata, and provide standard annotation tools. Researchers, however, still must assemble these pieces into a coherent workflow themselves.

Meanwhile, LLMs have become a standard instrument for text analysis. However, hallucinations and prompt sensitivity make their results hard to verify and reproduce.

The Language Use Case positions DataGEMS as a transparent workflow layer on top of such existing resources and methods. DataGEMS does not let an LLM answer questions directly from its parametric knowledge. Instead, it breaks the question into explicit steps and grounds each step in the data. Retrieval relies on content-aware similarity search. Because it compares meaning rather than surface form, it is designed to extend across languages and language variation. Established natural language processing (NLP) methods compute interpretable, symbolic evidence for quantitative textual analysis, such as frequencies, part-of-speech (POS) patterns or distinctive terms. The LLM then interprets and summarizes evidence from retrieved data and methods rather than replacing it, where every intermediate result stays visible to the user. Experts keep control over the analytical process, while users without programming skills (or without the specialized vocabulary of a field) can start with a plain question and engage with the underlying complexity step by step.

The use case builds on a collection of historical and contemporary encyclopedias: EncycNet (Hagen et al. 2020), the 19th-century Encyclopaedia Britannica (Logan and Greenberg 2019), Diderot and d’Alembert's *Encyclopédie* (Hagen 2026a), and cross-lingually aligned Wikipedia articles (Hagen 2026b). Encyclopedias are an ideal test bed because they combine all three dimensions of variation mentioned above in one type of resource: The data currently covers German, English, and French; they span more than three centuries; and they aim to cover the entire breadth of human knowledge.

The five pilot studies designed around specific usage scenarios in the Language Use Case share a general workflow. First, a natural language question is decomposed into key objectives and constraints, where disambiguation is employed if necessary. Next, relevant text passages are retrieved across datasets - the user may have additionally selected the datasets themselves – and linguistic features are extracted from them. Finally, results are synthesized into an answer that links back to the source of excerpts.

The pilots differ in which steps they emphasize, whom they address, and how much of the pipeline they expose. They range from exploring a retrieved corpus through linguistic features to answering domain questions, tracing how a single word changes in meaning, explaining content at a chosen level of complexity, and making these workflows transparent and reusable. All of them build on the retrieval and feature components of the first pilot in particular: the feature-based corpus view. This pilot has already been deployed, and we describe it here in detail.

The feature-based corpus view addresses a common first step in text-based research: assembling a corpus on a topic or around certain criteria and getting an overview of its content and characteristics before any close reading. The user describes the desired texts in natural language, and selects which features to compute (see Figure 6). Cross-dataset discovery then retrieves matching passages in two stages: broad candidate discovery and fine-grained selection using LLM judges. In-dataset discovery then computes the selected features on the remaining passages; it currently supports sentiment profiling, term frequency and collocation calculation.

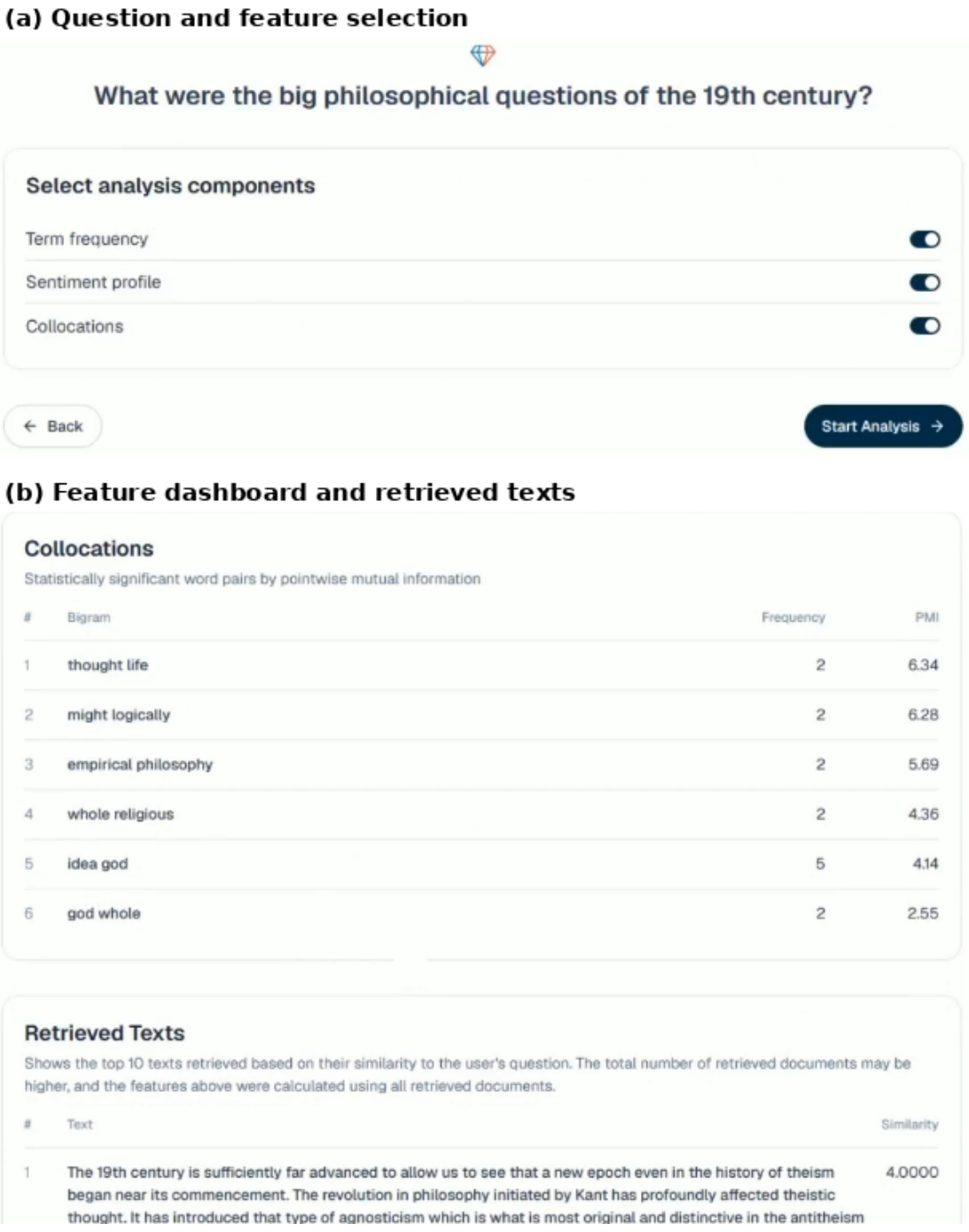

*Figure 6: Language use case: Given a natural language question, retrieve a set of linguistic features such as term frequency, sentiment profile and collocations of words.*

The user may also explore the exact passages that were retrieved. This division of labor follows the neurosymbolic approach outlined above: neural retrieval finds the relevant texts, while established, transparent methods compute the features that describe them. Users thus receive a corpus together with its linguistic profile in about 20 seconds instead of assembling it by hand. On that basis, they can decide whether the corpus suits their research questions.

A first version of the feature-based corpus view is already deployed and tested. Retrieval was evaluated on a newly created benchmark of eight user questions. A linguist decomposed these into 28 sub-questions and annotated them with 100 relevant text spans from all English encyclopedias (the benchmark also contains reference answers for each question and will also be used to evaluate the summaries of the domain-specific pilot). On this benchmark, the system reaches a recall of 83.3% at an average response time of about 20 seconds.

In a small workshop setup with five external linguists, participants rated the clarity of the dashboard (4.2/5) and the relevance of the retrieved texts (4.0/5) highly. They rated perceived transparency (3.6/5) and how well the available features cover their needs (3.2/5) lower. These results set the direction for the next iterations.

First, the next pilots will make more features, more varied functionality, and an export function available. In addition, the interface needs to explain the existing steps better, so that users can follow how a result was produced.

### *C. Meteorology*

Civil protection, urban and regional planning, and climate-sensitive sectors such as tourism, energy, and agriculture all rely on weather and climate information. Yet the underlying data remains difficult to access. Reanalysis datasets such as Copernicus ERA5-Land (Muñoz-Sabater et al. 2021) and auxiliary layers such as CORINE Land Cover are distributed as multidimensional arrays in NetCDF, GRIB, or GeoTIFF. Working with these formats requires scripting experience and knowledge of meteorological conventions that most end users lack. The use case addresses various user communities identified during the requirements phase of the project, including climate scientists, civil protection authorities, urban and regional planners, and sectoral decision makers.

A question that looks simple to a meteorologist illustrates the symbolic-to-numeric gap described by Zhang et al. (2026): "How many heat waves did Athens experience between 2001 and 2020?" Answering it involves three steps. The place name "Athens" must be translated into a set of grid cells, since the data is indexed by latitude and longitude. The term "heat wave" does not correspond to any stored variable. It has to be expressed as a rule on daily maximum temperature (a threshold exceeded on a minimum number of consecutive days), applied after converting values from Kelvin, with the threshold chosen according to local climatology (Galanaki et al. 2022). Finally, the resulting query has to scan two decades of gridded data and still return fast enough for interactive use.

In DataGEMS, these steps are handled by the Weather Data Query Service (WDQS). Reanalysis and geospatial layers are ingested from their native array formats into a PostgreSQL data access layer. For each incoming question, the natural language interpretation service first resolves locations: place names are looked up in Wikidata, and their bounding boxes or exact administrative boundaries are retrieved from OpenStreetMap. Meteorological concepts are then mapped to an OWL ontology developed together with NOA meteorologists, which encodes event definitions and climate indices together with their unit conversions. Because thresholds are stored in the ontology and not hard-coded, a definition can be adapted to regional climate and displayed alongside the answer, so users can see exactly which criterion was applied.

A similar mechanism links everyday terms such as "lake" or "city" to the corresponding CORINE classes. Before execution, the query planning component rewrites expensive spatial predicates into forms that can exploit database indexes. Results are returned as tables, charts, maps, georeferenced files or short written summaries.

The service was evaluated on 7,520 natural language/SQL pairs generated from 161 seed questions prepared and verified, covering various locations in Greece and Switzerland. Adding the WDQS components to two open-source Text-to-SQL systems increased execution accuracy almost fivefold in the best case (from 10.4% to 49.6% for OpenSearch-SQL). Query rewriting cut execution times by up to two orders of magnitude and eliminated the timeouts previously observed for exact spatial queries (Zhang et al. 2026).

A further finding concerns the trade-off between speed and precision. When a region is approximated by its bounding box, 59% of the answers differ by more than 1% from those obtained with the exact boundary. For the 2010 precipitation anomaly in Zurich (relative to 1981–2010), the approximation gives +0.54 mm/day instead of +0.09 mm/day. That is enough to change the interpretation from a near-normal year to a wetter-than-normal one. For this reason, the choice between exact and approximate answers is left to the user.

The use case is validated through six pilots. Each one increases data volume, spatial resolution, heterogeneity or operational constraints, and together they extend the service from Greece and Switzerland to Spain and Portugal:

**UC3P1 Weather Data Query Service (WDQS):** Natural language access to ERA5-Land for Greece and Switzerland, with results available as downloadable tables, charts and maps. Predefined query templates (e.g., "heatwave days", "monthly rainfall") support non-expert users. Besides the benchmark above, evaluation considers answer reproducibility, response time and users' assessment of plausibility. The first evaluation round involves 10–20 pilot users, including internal experts and selected stakeholders.

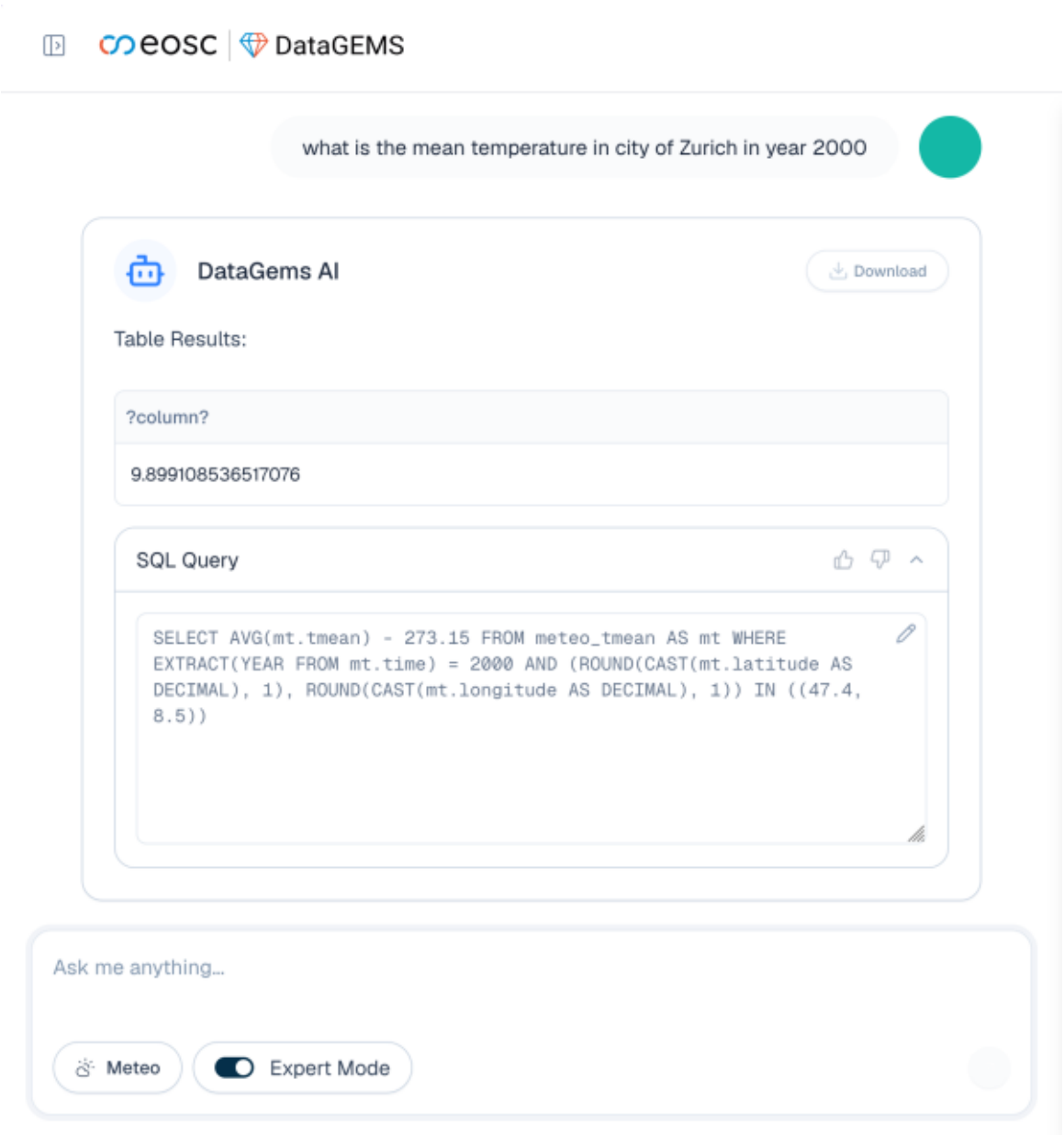

*Figure 7: Meteo use case showing how a natural language question is translated into the database query language SQL.*

**UC3P2 Expanded WDQS (WDQS+):** Elevation, CORINE land cover and population density are added, so users can relate climate indicators to terrain, land use and exposed population through spatial joins and zonal statistics. Cross-dataset results are checked against independently computed references.

**UC3P3 Refactored WDQS (WDQS-R):** The service is ported to the higher-resolution CERRA regional reanalysis (Ridal et al. 2024), which also covers sea areas, and the domain is extended to Spain and Portugal. Portability and scalability are tested by comparing relational and PostGIS data services in terms of numerical consistency and query stability.

**UC3P4 Historical Weather Station Data over Greece**: Daily observations from 53 long-term NOA stations become queryable through the same interface and are updated every day. Station-based indicators (e.g., mean annual precipitation, consecutive dry days) are validated against independent reference scripts, and missing data are reported explicitly.

**UC3P5 Live Weather Watch**: Sliding-window anomaly detection is applied to near-real-time data from NOA's automated station network. Point and sequence anomalies, as well as threshold exceedances, are shown on a map-based dashboard used by NOA meteorologists. As this data is not open, raw observations are processed internally without being stored, and only aggregated outputs are exposed. Evaluation focuses on latency, alert correctness, and operational relevance.

**UC3P6 Online Media Crawling for High-Impact Weather Events**: An exploratory pilot that extracts reported impacts, locations and event characteristics from selected online media and makes them queryable in natural language. It connects meteorological hazards with their reported societal impacts and adds unstructured text to the data handled by the use case.

Across these pilots, the weather use case exercises DataGEMS on gridded, tabular, streaming and textual data.

# VI. Open Challenges and Practical Guidelines

Despite recent advances in intelligent dataset discovery, several challenges remain open across heterogeneous data management, artificial intelligence, and domain-specific applications.

A major challenge raised by DataGEMS is **AP Management.** Formalizing a full-fledged AP

management algebra will allow systems to dynamically infer, compose, and recombine modular operators such as text-to-SQL data exploration, cross-dataset discovery, and reinforcement learning model inference, without requiring complete end-to-end workflow retraining. By evaluating candidate AP subgraphs over fine-grained execution histories spanning system runtime, data quality, human engagement, and ecological carbon footprint, AP retrieval can be framed as a novel discrete multi-objective selection problem. A primary research frontier is therefore to expand subgraph matching for AP retrieval by concurrently unifying structural similarity, operator semantic similarity, and execution semantics using Graph Neural Network embeddings and path dominance pruning. By formalizing an AP management algebra and scalable hybrid vector-graph indexing, future dataset search can achieve automated, cost-optimal pipeline reusability across millions of heterogeneous AI models.

Another challenge concerns the **reliability and explainability of AI-assisted analysis**. LLMs can support query interpretation and the synthesis of retrieved evidence, but their outputs must remain verifiable. Reproducible workflows, explicit uncertainty reporting, and expert validation are particularly important in scientific and educational applications.

Finally, practical adoption requires **evaluation across different domains and user communities**. Benchmark-based testing should be complemented by expert assessment and user studies measuring relevance, correctness, transparency, usability, and task effectiveness. The DataGEMS use cases in meteorology, language resources and mathematics education illustrate the importance of combining reusable platform services with domain-specific knowledge and validation procedures. Future research should investigate how such architectures can generalize across domains while maintaining trustworthy results, efficient execution, and meaningful user control.

## VII. Conclusion

In this paper we presented DataGEMS – short for Data Discovery Platform with Generalized Exploratory, Management, and Search Capabilities. We have described the main architecture of the system and how DataGEMS can be applied to tackle challenging use cases from mathematics, language and weather research.

The next step of the project is to make the system available to a wider user community and thus enhance usability further based on feedback from real users solving real-world challenges.

## VIII. Acknowledgements

This work was supported by DataGEMS, funded by the European Union’s Horizon Europe Research and Innovation Programme, under grant agreement number 101188416.